\documentclass[11pt,letterpaper]{article}
\usepackage{lmodern}
\usepackage[margin=1in]{geometry}
\usepackage{amsmath,amssymb,booktabs}
\usepackage{microtype}
\usepackage[hidelinks,pdfauthor={Chang Xu and Eunsun Kim},pdftitle={Auditing Human-AI Agreement in E-Commerce Evaluation}]{hyperref}
\title{Auditing Human--AI Agreement in E-Commerce Evaluation}
\author{Chang Xu \and Eunsun Kim}
\date{}
\begin{document}
\maketitle
\begin{center}\small
Accepted at the LLM4ECommerce Workshop, WSDM 2027.\\
Author version. ACM DOI: \href{https://doi.org/10.1145/3862323.3877342}{10.1145/3862323.3877342}.\\
\copyright\ 2027 the authors. Licensed under \href{https://creativecommons.org/licenses/by/4.0/}{CC BY 4.0}.
\end{center}
\begin{abstract}
E-commerce researchers use large language models to judge whether products match shoppers' searches and to classify records such as billing requests. To compare these models with human raters, some studies combine human and model ratings into one agreement score, or compare the model with the human majority vote. Neither comparison directly answers whether the model agrees with an individual human rater as often as two humans agree with each other. We show that adding a model rating to each item in an unchanged human panel can leave the pooled Fleiss' kappa unchanged even when the model's direct match rate is higher or lower than the agreement rate between humans. For a billing benchmark, we use the published kappa values and released human label frequencies to bound direct agreement, provided the pooled score adds one model rating to the same five original human ratings on every test record. Separately, in a product-search study, some model configurations exceeded that study's fixed human--human baseline when compared with majority votes but not when compared with individual ratings. We recommend reporting model--human and human--human match rates on the same items, together with human and model label frequencies.
\end{abstract}

\section{Introduction}
When a retailer evaluates product search, the relevance labels determine which results count as useful. A language model can produce such labels or categorize billing requests, but teams deciding how to use those labels need to know what comparisons establish agreement with people. Agreement with an individual rater, agreement with a majority vote, and agreement pooled across a panel that includes the model answer different questions. None alone establishes correctness.

These alternatives already matter in e-commerce. Ke et al.\ append one model label to each human panel for a billing benchmark \cite{ke}. Hosseini et al.\ report product-search agreement with both original rater slots and the human majority vote \cite{hosseini}. We show what pooled scores can identify about direct agreement, including how to bound it from the published billing result and human ratings under a common-panel assumption. We then test which product-search comparisons with a human baseline survive changing the reference from the majority vote to original ratings.

Cross-group agreement is established \cite{vanbelle}; the human reference depends on how chance is modeled \cite{warrens,vanoest}. The contemporaneous preprint by Omar et al.\ derives pair and marginal decompositions for a population-level test that holds panel size fixed and replaces a human with a model \cite[App.~C.2, Eqs.~3--4]{omar}. The same algebra specializes to our comparison of two finite panels: an unchanged human panel and the larger panel obtained by appending one model label. We use that specialization to audit reported aggregates and give finite counterexamples, not to introduce a new coefficient or conduct a replacement test. Calderon et al.\ test whether an LLM can replace a human annotator \cite{calderon}. He et al.\ test whether a model is distinguishable from human annotators \cite{he}. We instead ask what a published aggregate tells us about direct agreement on a fixed panel.

\section{What does a pooled score identify?}
Two human ratings and one model rating make three pairs on an item. If the humans assign $(0,1)$ and the model assigns $1$, the human pair does not match, one of the two model--human pairs matches, and one of all three pairs matches. Now consider $N$ equally weighted items, each with the same $m\ge2$ original human ratings and one model rating from a common nominal label space. Let $H$ denote the share of matching human pairs, $X$ the share of matching model--human pairs, and $M$ the share of matches across all pairs in the augmented panel. Count each relevant pair equally on the same items. Let $h,a$ be human and model label-frequency vectors, $z=(mh+a)/(m+1)$ the pooled vector, and $d=h^\top a$. Define human and mixed Fleiss scores $u,v$ \cite{fleiss} and a direct score $x$ by subtracting the respective chance rates $h^\top h,z^\top z,d$ and dividing by one minus the same rates. These are independent-draw reference probabilities, not assumptions about the observed ratings. All denominators must be positive. The direct coefficient $x=(X-d)/(1-d)$ averages observed and expected match rates across pairs before adjusting for chance, as in Schouten's approach \cite{schouten,vanbellediss}; it is not the unweighted average of individual Cohen scores. Vanbelle and Albert instead divide $X-d$ by $p_m-d$, where $p_m$ is the mean of the largest human label fraction on each item \cite[Eqs.~23--28]{vanbelle}.

Counting pairs gives $2X=(m+1)M-(m-1)H$. Thus $H,M$ identify the raw direct rate, while $u,v$ identify it if both frequency vectors are also available. Substituting the chance corrections gives
\begin{equation}
 (1-d)(x-u)=
 \begin{aligned}[t]
 &\frac{(1-u)\lVert h-a\rVert^2}{2(m+1)}\\
 &\quad+\frac{m+1}{2}(v-u)(1-z^\top z).
 \end{aligned}
 \label{eq:decomp}
\end{equation}
To obtain Eq.~\eqref{eq:decomp}, substitute $X=x+(1-x)d$, $H=u+(1-u)h^\top h$, and $M=v+(1-v)z^\top z$ into the pair-counting identity. The marginal term simplifies because $(m+1)z^\top z-(m-1)h^\top h-2d=\lVert h-a\rVert^2/(m+1)$. When $h=a$, the chance rates coincide and $x-u=(m+1)(v-u)/2$.

At an exact pooled tie ($v=u$), $x\ge u$, strictly if $u<1$ and $h\ne a$. The adjusted advantage is driven by the marginal discrepancy under the tie constraint, not by raw match advantage: $X-H=(m+1)(1-u)(z^\top z-h^\top h)/2$, whose sign can go either way. If instead one uses separate fixed-rater marginals to compute each pair's chance agreement \cite{conger,vanbellediss}, the mixed score is a weighted average of the human-only and direct scores after that adjustment, with weights proportional to pair counts times one minus pair-specific mean chance agreement. An exact pooled tie then does transfer to a direct tie.

\paragraph{A finite counterexample.}
Take four fixed human rating slots: 13 items have $(0,0,0,0)$ and the other 14 all have $(0,0,1,1)$ in that slot order. One model assigns 1 to two of the latter items; another assigns 1 to six of the first type and 11 of the latter. Both otherwise assign 0. In each case $u=v=1/10$. The human raw match rate is $53/81$. The direct match rates, $20/27$ and $14/27$, lie on opposite sides. The direct adjusted rates $26/215$ and $59/410$ both exceed $u$, but not the fixed-rater human-only Conger reference $13/67$ for these slots \cite{conger}.

\section{Auditing e-commerce evaluation}
\subsection{Billing: bounding an unreported direct rate}
Ke et al.\ present BillSC, a billing-category benchmark with five human labels per record \cite[Tables~1--2 and Sec.~5.1]{ke}. Their Table~1 lists $83.50\%$ beside the full corpus size of 1,500. The pinned evaluator instead selects 1,000 Chinese records at zero-based offsets 300 through 1299.\footnote{ANT-OR repository at tree
\texttt{a6f2693c1e4fa1efe}\allowbreak\texttt{11b3b9fe286b93d2}\allowbreak\texttt{a9316fd}:
\url{https://github.com/Krueske/ANT-OR}.
See \path{utils/load_task.py}, \path{src/evaluate_antor.py}, and \path{utils/compute_fleiss_kappa.py}.}
Our human-only replay gives $83.50\%$ on that slice and $82.46\%$ on the full release. Each selected record contains all five original labels.

Table~2 reports $83.82\%$ for Fleiss agreement after adding ANT-OR's label. The release lacks the historical model outputs and eligible record IDs. The scorer can omit invalid model outputs, so reproducing the human-only figure does not establish the historical augmented cohort. The bounds in Table~\ref{tbl:bill} apply if all records of the same slice contributed the original five labels and one model category each.

\begin{table}[t]
\centering
\caption{BillSC separates replayed human data from the published model summary. Direct bounds require complete augmentation of the same 1,000-item slice, with one strict nominal model label per item. Here pp denotes percentage points.}
\label{tbl:bill}
\small
\begin{tabular}{ll}
\toprule
Evidence & Value\\
\midrule
Replayed human-only Fleiss, test slice & $.834969$\\
Replayed human-only Fleiss, full data & $.824581$\\
Published augmented Fleiss, ANT-OR & $.8382$\\
Conditional lower bound on $X-H$ & $+0.08$ pp\\
Conditional lower bound on $x-u$ & $+.00265$ (unitless)\\
\bottomrule
\end{tabular}
\end{table}

\paragraph{Bounding direct matches.}
Let $C_j$ and $A_j$ count human and model labels in category $j$. The augmented chance term obeys
\[
 z^\top z=\frac{\sum_j(C_j+A_j)^2}{6000^2}
 \ \ge\ \frac{\sum_j C_j^2}{6000^2}.
\]
Using the lower rounding endpoint $v=.83815$ and the replayed $H=.8456$ gives $X>.8449706$ by substitution in
\[
 X=3v+3(1-v)z^\top z-2H.
\]
A model label outside the human vocabulary cannot match any human label. At most five pairs match per supported label, so at least 845 of the 1,000 model labels must be in that vocabulary.

To sharpen the chance bound, distribute 845 extra votes over the observed human counts to minimize squared frequencies. The continuous minimum levels the 13 smallest counts at $1230/13$ and leaves the rest unchanged. This gives $z^\top z\ge2459519/52000000$ and $X\ge .8462157$. The continuous bound gives about 4,231.08 matches among 5,000 eligible pairs. Rounding the lower bound up to an integer gives at least 4,232 matches, compared with 4,228 at the human rate. This yields $+0.08$ percentage points rather than the approximately $+0.06$ points of the continuous bound. Under the stated panel assumption, this is consistent with a small positive direct gap; it neither establishes the historical cohort nor demonstrates a practically meaningful advantage.

For adjusted agreement, expanding $z$ gives
\[
 \frac{1-z^\top z}{1-d}\ge\frac{2m}{(m+1)^2}.
\]
Since $v>u$ here, Eq.~\eqref{eq:decomp} gives $x-u\ge m(v-u)/(m+1)>.00265$. The separate Hit@2 metric permits string containment, not just strict category matches, and is not used here. These bounds concern agreement on the specified panel, not sampling uncertainty or meaningful superiority.

\subsection{Product search: changing the reference}
Hosseini et al.\ report relevance evaluations for 10,000 query--product pairs in each of English and German \cite{hosseini}. Two slots (A1 and A2) supply the original labels, with a third rating for disputes. The majority vote is a consensus label, not the third rater's judgment alone. We compare the mean of the model's agreement with A1 and A2 to raw A1--A2 agreement, a like-for-like individual-rating comparison. For contrast, we subtract the same baseline from model--majority agreement. That subtraction reproduces the comparison being audited, but uses unlike reference targets. Adjudication can favor a model that follows consensus; agreement with consensus need not be higher for every model. Slots need not represent the same person across all items.

\begin{table}[t]
\centering
\caption{Model agreement minus raw A1--A2 agreement (percentage points), computed from Hosseini et al.'s Table 3. D: direct two-slot mean; C: human majority vote. G: query-specific guidance. Bold signals opposite signs across targets. All signs are stable to the displayed rounding. Values shown here use the printed centers.}
\label{tbl:ecir}
\small
\setlength{\tabcolsep}{4pt}
\begin{tabular}{@{}lrrrr@{}}
\toprule
& \multicolumn{2}{c}{English} & \multicolumn{2}{c}{German}\\
Configuration & D & C & D & C\\
\midrule
G: LLM-text & $\mathbf{-.35}$ & $\mathbf{+2.60}$ & $\mathbf{-.45}$ & $\mathbf{+.90}$\\
G: MLLM-text & $+.70$ & $+4.10$ & $+.85$ & $+2.60$\\
G: MLLM-multi & $+1.90$ & $+5.40$ & $+2.05$ & $+4.20$\\
G: MLLM-multi (Turbo) & $\mathbf{-.35}$ & $\mathbf{+2.70}$ & $\mathbf{-.30}$ & $\mathbf{+1.50}$\\
No G: LLM-text & $-4.25$ & $-2.60$ & $-8.35$ & $-8.30$\\
No G: MLLM-text & $-3.10$ & $-1.50$ & $-7.40$ & $-7.10$\\
No G: MLLM-multi & $\mathbf{-1.50}$ & $\mathbf{+1.40}$ & $-3.75$ & $-.60$\\
\bottomrule
\end{tabular}
\end{table}

Five of 14 configuration--language gaps change sign across these two comparisons (Table~\ref{tbl:ecir}). The lead guided model is above the human baseline for both label references and languages. The sign switches hold even allowing the published values to vary by half the displayed rounding unit, using the same baseline in both gaps. Four of the five switches have direct gaps of 0.30--0.45 percentage points in magnitude. While rounding cannot account for them, these aggregate rates do not establish that the corresponding population gaps differ from zero. These are descriptive comparisons on the published data, not evidence about which judgments are correct.

\subsection{Shopping assistants: reading a displayed tie}
STARe reports $.61$ for both HJ and HJ+LLM in Content substance \cite[Table~2 and Sec.~5.2]{stare}. The definition of HJ+LLM and matched weights for this rubric are not fully documented. We ask what these printed values could establish \emph{if} they came from the same four human ratings plus one model rating per item. Both unrounded scores would lie in $[.605,.615]$.

\paragraph{Rounding sensitivity.}
Set $g=x-u$, $D=1-d$ and $t=1-x$. Pairing each model label with an original human rating gives total variation $\mathrm{TV}(h,a)\le 1-X=tD$. Consequently $\lVert h-a\rVert^2\le 2t^2D^2$ and
\[
 \frac{1-z^\top z}{D}\le 1+.6t.
\]
For $g=-b<0$, Eq.~\eqref{eq:decomp} implies $b\le .025[1+.6(.395+b)]$, which gives $b<.032$. For $g\ge0$, $t\le .395-g$ and
\[
 g\le .079t^2+.025(1+.6t).
\]
The right-hand bound using $t=.395-g$ decreases in $g$ and is below $.041$ at $g=.041$. Thus $-.032<g<.041$ under the assumed construction. This is a range for the rounding uncertainty, not a sampling interval.

\paragraph{Neither sign can be excluded.}
Take 153 all-zero and 153 all-one items plus 97 complementary item pairs with one versus three positive humans. A model follows the majority except on 48 or 49 complementary pairs. Human and model marginals agree, and both pooled scores display as $.61$ in either case. Nevertheless, the direct gaps are $+.002$ and $-.002$. These are constructed panels, not STARe observations. The two separate bootstrap intervals in the source do not give a paired interval for the direct gap.

\section{Reporting direct agreement}
Report $H$ and $X$ on the same items. If reporting adjusted agreement, show the separate model and human label frequencies, their squared discrepancy $\lVert h-a\rVert^2$, and the chance rate used for each coefficient. Specify the label space, panel size, item weights, exclusions, and whether a consensus label used original ratings or an adjudication step. If the question is agreement with consensus, report that separately. The argument here covers complete, uniformly weighted, single-label panels; it does not establish validity, shopping outcomes or interchangeability of raters. For incomplete panels, report missingness and compare on a common set of items or define explicit pair weights. For graded labels, distinguish exact from weighted agreement; the stated nominal bounds do not automatically extend to the weighted case.

\paragraph{AI use.}
We used OpenAI's ChatGPT to assist with research design and analysis, code and verification, and manuscript drafting and revision.


\begin{thebibliography}{13}
\bibitem{fleiss} Joseph L. Fleiss. 1971. Measuring nominal scale agreement among many raters. \emph{Psychological Bulletin} 76, 5, 378--382. \url{https://doi.org/10.1037/h0031619}
\bibitem{hosseini} Kasra Hosseini, Thomas Kober, Josip Krapac, Roland Vollgraf, Weiwei Cheng, and Ana Peleteiro Ramallo. 2025. Retrieve, Annotate, Evaluate, Repeat: Leveraging Multimodal LLMs for Large-Scale Product Retrieval Evaluation. In \emph{Advances in Information Retrieval} (ECIR), LNCS 15572, 149--163. \url{https://doi.org/10.1007/978-3-031-88708-6_10}. Public author manuscript: arXiv:2409.11860.
\bibitem{stare} Akash Kumar Singh, Digvijay Singh Bhadouria, Flint Luu, Pierre Yves Vandenbussche, Pinchu Sabu, Sanket Thapliyal, Vikram Vishal Singh, Vishal Shivhare, and Wenjia Xie. 2026. Structured \& Tiered Agentic Response Evaluation (STARe): LLM-Judge Framework for Conversational Shopping Agents. In \emph{SIGIR Workshop on eCommerce}, CEUR Workshop Proceedings 4250. \url{https://ceur-ws.org/Vol-4250/paper787.pdf}
\bibitem{vanbelle} Sophie Vanbelle and Adelin Albert. 2009. Agreement between an isolated rater and a group of raters. \emph{Statistica Neerlandica} 63, 1, 82--100. \url{https://doi.org/10.1111/j.1467-9574.2008.00412.x}
\bibitem{vanbellediss} Sophie Vanbelle. 2009. \emph{Agreement between Raters and Groups of Raters}. Doctoral dissertation, University of Li\`ege, Chapter 4, 85--88. \url{https://orbi.uliege.be/handle/2268/39575}
\bibitem{vanoest} Rutger van Oest and Jonas Moss. 2026. Quadratically Weighted Agreement Coefficients: Interpretations and Connections. \emph{Psychometrika} 91, 3, 1069--1091. \url{https://doi.org/10.1017/psy.2026.10085}
\bibitem{warrens} Matthijs J. Warrens. 2010. Inequalities between multi-rater kappas. \emph{Advances in Data Analysis and Classification} 4, 4, 271--286. \url{https://doi.org/10.1007/s11634-010-0073-4}
\bibitem{omar} Nagham Omar, Rotem Dror, Almog Gueta, Avigdor Gal, Roi Reichart, and Nitay Calderon. 2026. AltRA-Test: An Alternative Annotator Test for LLM Judges Without Shared Annotators. Preprint, arXiv:2611.26073v2. \url{https://arxiv.org/html/2611.26073v2}
\bibitem{ke} Xiaopeng Ke, Zhixin Wang, Xuebo Liu, Xinyu Ma, Xing Zheng, Bowen Song, Weiqiang Wang, and Min Zhang. 2026. Can LLM Annotators Match Human Consistency? Benchmarking Human Agreement and Optimizing Multi-Agent with Contrastive Knowledge. In \emph{Findings of the Association for Computational Linguistics: EMNLP 2026}, 24970--25003. \url{https://doi.org/10.18653/2026.findings-emnlp.1182}
\bibitem{schouten} H. J. A. Schouten. 1982. Measuring pairwise interobserver agreement when all subjects are judged by the same observers. \emph{Statistica Neerlandica} 36, 2, 45--61. \url{https://doi.org/10.1111/j.1467-9574.1982.tb00774.x}
\bibitem{conger} Anthony J. Conger. 1980. Integration and generalization of kappas for multiple raters. \emph{Psychological Bulletin} 88, 2, 322--328. \url{https://doi.org/10.1037/0033-2909.88.2.322}
\bibitem{calderon} Nitay Calderon, Roi Reichart, and Rotem Dror. 2025. The Alternative Annotator Test for LLM-as-a-Judge: How to Statistically Justify Replacing Human Annotators with LLMs. arXiv:2501.10970. \url{https://arxiv.org/abs/2501.10970}
\bibitem{he} Jiaman He, Zikang Leng, Dana McKay, Damiano Spina, and Johanne R. Trippas. 2025. Can We Hide Machines in the Crowd? Quantifying Equivalence in LLM-in-the-loop Annotation Tasks. \url{https://doi.org/10.1145/3767695.3769508}
\end{thebibliography}
\end{document}